\documentclass[prx,twocolumn,superscriptaddress,nofootinbib]{revtex4-2}
\usepackage{graphicx}
\usepackage{amsmath,amssymb}
\usepackage{hyperref}
\date{July 2026}

\begin{document}

 \title{Hamiltonian-Informed Neural Network Reconstruction of Spectral Functions in the Impurity Hubbard Model}
\author{Sayan Mitra}
\affiliation{Department of Physics and Astronomy, Iowa State University, Ames, Iowa 50011, USA}
\affiliation{Ames National Laboratory, U.S. Department of Energy, Ames, Iowa 50011, USA}
\author{Shouvik Sur}
\affiliation{Rice Center for Quantum Materials, Rice University, Houston, TX 77005, USA}
\author{Chandan Setty$^\dagger$}
\affiliation{Department of Physics and Astronomy, Iowa State University, Ames, Iowa 50011, USA}
\affiliation{Ames National Laboratory, U.S. Department of Energy, Ames, Iowa 50011, USA}

\begin{abstract}
  Calculating single-particle spectral functions in strongly correlated systems is costly because the Hilbert space grows exponentially. We train a convolutional neural network (CNN) on exact-diagonalization (ED) data to predict the momentum-resolved spectrum of a one-dimensional Hubbard model with a local potential impurity. Given the particle-addition and particle-removal Hamiltonians and the half-filled ground-state energy and wave function, the CNN reproduces the broad Hubbard bands and the evolution of a sharp in-gap zeron tied to a Green’s-function zero. Once trained, it scans impurity strength rapidly and accurately without repeated diagonalization of the addition/removal sectors.  Grad-CAM attribution, however, assigns mixed sector contributions to each Hubbard band, which we trace to rotations that mix the input channels typical of neural networks. These results establish a proof-of-concept for Hamiltonian-informed surrogates while exposing a key vulnerability of neural networks: that speed and accuracy do not imply physics learning.
\end{abstract}

\maketitle

\section{Introduction}

The single-particle spectral function  provides a direct connection between a microscopic many-body Hamiltonian and the elementary particle-addition and particle-removal excitations of a quantum system~\cite{Bruus-Flensberg2004, Giuliani-Vignale2005}. It is also the central theoretical quantity measured by momentum- and spatially resolved spectroscopies such as angle-resolved photoemission spectroscopy and scanning tunneling spectroscopy in quantum materials~\cite{Damascelli2003,Fischer2007}. In strongly correlated systems, interactions can redistribute spectral weight into broad incoherent structures, open correlation-driven gaps, and invalidate a description based solely on weakly interacting quasiparticles~\cite{Georges1996,Imada1998}. Calculating these spectra in a controlled manner is therefore a basic but computationally demanding many-body problem. Exact diagonalization (ED) provides numerically exact results for finite clusters without mean-field or perturbative approximations, but the exponential growth of Hilbert space severely limits the accessible system sizes~\cite{Dagotto1994,WeisseFehske2008,NoackManmana2005}. Dynamical observables are particularly costly because their evaluation requires information from several particle-number sectors and either extensive diagonalization or repeated Krylov-space operations~\cite{WeisseFehske2008,NoackManmana2005}.

Machine learning (ML) is emerging as a powerful accelerator for quantum many-body theory. Neural-network quantum states have been used to represent correlated wave functions~\cite{CarleoTroyer2017NQS,Choo2018NQSSymmetriesExcitations}, while restricted Boltzmann machines have been used to describe strongly correlated states and many-body thermodynamics~\cite{Nomura2017RBMStrongCorrelations,TorlaiMelko2016BoltzmannThermo}. ML has also enabled classification of quantum-phases~\cite{CarrasquillaMelko2017Phases} and accelerated density matrix renormalization group (DMRG) and  ~\cite{Valenti2026,Weber,Sheridan2021,Ganahl2023DMRGTPU} and dynamical mean field theory (DMFT)~\cite{Valenti2026,Weber,Sheridan2021} workflows. 
Neural approaches to dynamical observables span direct calculations of Green's and spectral functions~\cite{Hendry2019,Hendry2021,Koch2021} and surrogate predictions of local Green's functions and their spectra~\cite{Arsenault2014MLManyBodyAIM,Sturm2021ImpuritySpectraML},
dynamical spectra and small-cluster solutions~\cite{Koch2022,Walker2022}, molecular Green's functions and self-energies~\cite{Venturella2024ManyBodyGreenFunctionsML}, and Hubbard-model self-energies from mean-field descriptors~\cite{CardenesWuttig2026}.
ML has further advanced analytic continuation from imaginary-frequency data~\cite{Zhang2022MLAnalyticContinuation}.
Once trained, such models can reduce the need for repeated ED, numerical renormalization-group, Lanczos, or Chebyshev calculations.
However, predicting interacting spectral functions directly from structured many-body Hamiltonian matrices and ground-state information using neural networks remains relatively unexplored. This operator-level formulation raises three central questions. First, can a model learn spectra containing features with widely separated intensity and frequency scales, rather than minimize its global error by reproducing only the dominant spectral weight? This question is especially relevant near phase boundaries or cross-over phases due to their distinct physical behaviors. Second, does rapid inference provide a genuine computational advantage once the costs of generating the training data and training the model are included, and how many predictions are required to reach this break-even point? Third, because the particle-addition and particle-removal Hamiltonians are supplied as distinct inputs, can target-specific attribution recover their known sector-resolved roles in the output spectrum? The first and third questions are particularly demanding because spectral weight arises from correlated transitions involving both particle-number sectors, while narrow features may depend on subtle, spatially distributed many-body correlations.

\begin{figure}[t]
    \includegraphics[width=1\linewidth]{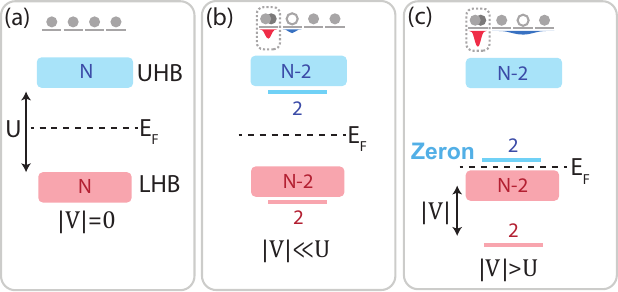}
    \caption{\label{fig:DoS}Schematic density of states illustrating the evolution of the Hubbard bands under a negative local impurity potential $V$. (a) At half-filling and $|V|=0$, the lower Hubbard band (LHB) and upper Hubbard band (UHB), containing equal numbers of states, are separated by the Mott gap of order $U$, with the Fermi energy $E_F$ lying inside the gap. (b) For a weak impurity potential, $|V|\ll U$, quantum tunneling allows an electron from a neighboring site to occupy the impurity site, producing a local doublon-holon configuration. The holon is localized near the impurity site. Consequently,  spectral weights for each spin split off from the LHB and UHB and appear close to the corresponding Hubbard-band edges. (c) For a strong impurity potential, $|V|>U$, there is change in phase as the doublon becomes strongly localized at the impurity site, while the associated holon is delocalized over the remaining lattice. The UHB-derived spectral weight is transferred into the Mott gap, forming the in-gap zeron state, and evolves toward the LHB with increasing $|V|$. In contrast, the LHB-derived spectral weight is shifted to lower energies approximately in proportion to $|V|$. }
\end{figure}

A local impurity in a Mott insulator provides a controlled setting in which to examine these questions. In the clean, half-filled system, strong on-site repulsion separates the spectrum into lower and upper Hubbard bands surrounding the Mott gap~\cite{Phillips2010,Wen2006,Meinders1993} [Fig.~\ref{fig:DoS}(a)]. Unlike a conventional band insulator, a Mott insulator can additionally support zeros of the single-particle Green’s function within the gap, associated with divergent structures in the electronic self-energy~\cite{AGD2012}. A nonmagnetic impurity transfers a small amount of spectral weight into the gap, producing a sharp feature between the Hubbard bands~\cite{Mitra2026, Setty2026, Si2024,Bena2025} [Fig.~\ref{fig:DoS}(b)]. As the impurity strength is increased across the holon localization–delocalization boundary, this in-gap excitation evolves toward the strong-impurity regime. In the unitary limit, its energy saturates signalling a zero of the clean local Green's function, producing the excitation termed a zeron~\cite{Mitra2026, Setty2026} [Fig.~\ref{fig:DoS}(c)]. The coexistence of broad Hubbard bands and a narrow, low-weight zeron across two distinct phases provides a stringent test of spectral learning: a model can achieve a small global error while smoothing, displacing, or missing the physically important in-gap feature.
Previous studies of impurities in correlated settings have learned spectra of the single-impurity Anderson model using kernel ridge regression  (KRR) trained on ED or numerical-renormalization-group (NRG) data~\cite{Arsenault2014MLManyBodyAIM,Sturm2021ImpuritySpectraML}, as well as neural networks trained on kernel-polynomial-method spectra~\cite{Walker2022}. Related work has applied generative adversarial networks to tensor-network data for quantum spin and doped Hubbard models~\cite{Koch2022}, and kernel ridge regression to molecular spectra computed using the Gutzwiller (GW) approximation or full configuration interaction~\cite{Venturella2024ManyBodyGreenFunctionsML}.

Convolutional neural networks (CNNs) provide a parameter-efficient architecture for this problem because weight-shared filters can detect repeating matrix patterns across consistently ordered Fock-space representations of the particle-addition and particle-removal Hamiltonians. Neural networks such as CNNs have an advantage over conventional descriptor-based linear or nonlinear regression methods in that they can learn physical descriptors directly from high-dimensional inputs rather than requiring all relevant features to be specified in advance. Further, their hierarchical structure may capture features at multiple spectral scales, while the separation of the two Hamiltonian sectors into distinct inputs permits a controlled test of target-specific attribution. We therefore ask whether a CNN can reproduce the full interacting spectrum, deliver a computational advantage over repeated ED calculations, and support attribution that recovers the expected sector-resolved physics.

To this end, we construct an ED-trained CNN surrogate for the momentum-resolved spectral function of a one-dimensional Hubbard model with a single-site nonmagnetic impurity. The model takes as input the many-body Hamiltonians in the particle-addition and particle-removal sectors, represented as structured matrices in a fixed Fock-space basis, together with the half-filled ground-state energy and wave function. It outputs the corresponding spectral function $A(k,\omega)$ on a prescribed momentum–frequency grid.  By varying the impurity potential ($V$), we generate a family of ED input-output pairs that continuously evolves from the clean Mott spectrum to the strong-impurity regime. This construction differs from parameter-only spectral surrogates: the CNN receives the many-body operator representation used in the ED calculation rather than only the scalar value of ($V$). At inference, the trained network bypasses diagonalization of the particle-addition and particle-removal sectors and the subsequent explicit reconstruction of the Green's function, although the half-filled ground-state calculation and the initial generation of training data remain necessary.

We benchmark the CNN predictions directly against ED and examine their dependence on training-set size, network architecture, spectral broadening, and frequency resolution. Across the full range of impurity strengths, on both sides of and across the holon localization–delocalization boundary, the network captures the principal spectral features: the global weight distribution across the lower and upper Hubbard bands and the emergence and evolution of the low-intensity in-gap zeron. The zeron remains the more demanding feature, with reconstruction accuracy decreasing as the broadening is reduced and the target peak becomes sharper. We quantify the computational advantage by including the initial training cost and determining the number of predictions required to outperform repeated ED calculations. Finally, we use gradient-weighted class activation mapping (Grad-CAM) to test whether the attribution recovers the expected distinction between the particle-addition and particle-removal sectors. Despite fast and accurate spectral predictions, Grad-CAM assigns nearly the same particle-addition-to-removal attribution ratio to the lower and upper Hubbard bands rather than recovering the expected sector selectivity expected of Hubbard bands. This property is consistent with the channel-rotation layers typical of CNNs as well as other neural networks, which mix information from the two input channels. The result shows that predictive fidelity and physically meaningful attribution are distinct requirements and that the latter must be independently validated in CNNs especially in strongly correlated electronic systems. Together, our results establish a controlled proof-of-concept for an operator-informed spectral surrogate that captures spectral evolution across a correlation-driven boundary, provides a quantifiable computational advantage, and provides concrete benchmarks and challenges for physical interpretability.

\section{Physics Model and Data Generation}

 The Hubbard model on a lattice of $L$ sites, with Coulomb interaction $U$ and a single-site non-magnetic impurity $V$, at site $l$ is described by the Hamiltonian

\begin{equation}
    H=-\sum_{i, j} \sum_\sigma t_{i, j} c_{i, \sigma}^{\dagger} c_{j, \sigma}+U \sum_i n_{i, \uparrow} n_{i, \downarrow} + Vn_l
    \label{eqn:hubbard}
\end{equation}

Here, $t_{i,j}=t$ is the nearest neighbor hopping, and $c_{i, \sigma}, n_{i, \sigma}$ are the annihilation and number operator at site $i$ and spin $\sigma$. ED is performed to evaluate the single-particle Green's-function.
The diagonal Green's-function, $\mathcal{G}^u_\sigma(k,\omega)$ is given as
\begin{multline}
    \mathcal{G}^u_\sigma(k, \omega)=\left\langle\psi_0^{(N)}\right| c_{k, \sigma} \frac{1}{\omega+E_0^{(N)}-\hat{H}+i\eta} c_{k, \sigma}^{\dagger}\left|\psi_0^{(N)}\right\rangle \\
    + \left\langle\psi_0^{(N)}\right| c_{k, \sigma}^{\dagger} \frac{1}{\omega-E_0^{(N)}+ \hat{H}+i\eta} c_{k, \sigma}\left|\psi_0^{(N)}\right\rangle
    \label{eqn:greens}
\end{multline}
Here $E_0^{(N)},|\psi_0^{(N)}\rangle $ are the $N$ particle ground state energy and eigenvector, and $k$ is momentum in reciprocal space $k=0,1\dots L\cdot2\pi/L$. The first term in Eq.~\ref{eqn:greens} is the single-particle addition term, which is measured via inverse photoemission (IPES), and the second term is the single-particle removal, measured using photoemission spectroscopy (ARPES)~\cite{Damascelli2003}.
The experimentally measured spectral functions are identified from numerical calculations 
\begin{equation}
    A_\sigma(k,\omega)=-\text{Im}[\mathcal{G}^u_\sigma(k,\omega)]
\end{equation}

At half filling, the particle-addition term in Eq.~\ref{eqn:greens} generates the upper Hubbard band (UHB) above the Fermi energy $E_F$, whereas the particle-removal term generates the lower Hubbard band (LHB) below $E_F$, producing a Mott gap of order $U$ [Fig.~\ref{fig:DoS}(a)]. These excitations correspond to poles of the Green's function and appear as peaks in $A_\sigma(k,\omega)$. After summing over momentum and spin, the integrated particle-addition and particle-removal spectral weights are both $N$ for an $N$-site half-filled system.
A weak attractive impurity, $V<0$ with $|V|\ll U$, enhances doublon--holon fluctuations: an electron can tunnel from a nearby site to the impurity, producing a small admixture of configurations with a doubly occupied impurity and a hole on the surrounding lattice [Fig.~\ref{fig:DoS}(b)]. The presence of the hole slightly lowers the energy required to add an electron, transferring a small amount of particle-addition spectral weight from the UHB to a feature just below it. Conversely, the attractive potential stabilizes electrons at the impurity site and therefore makes their removal slightly more costly, transferring particle-removal spectral weight from the LHB to a feature at lower energy. These processes produce two spin-degenerate impurity features---one derived from particle addition and the other from particle removal---corresponding to four spin-resolved contributions. Their spectral residues are determined by the associated many-body matrix elements.
Once $|V|$ becomes comparable to or exceeds $U$, the ground state becomes dominated by a localized doublon at the impurity and a compensating holon delocalized over the remaining sites [Fig.~\ref{fig:DoS}(c)]. The impurity thus binds one additional electron, giving two electrons in total at that site. Adding an electron to the delocalized holon becomes energetically favorable, and the particle-addition feature moves through the Mott gap as $|V|$ increases. In the unitary limit, its energy saturates signalling a zero of the clean local Green's function, forming the zeron. By contrast, removing an electron from the increasingly deep impurity level becomes progressively more costly, causing the particle-removal feature to shift approximately linearly toward lower energies.
The self-energy, defined as $\Sigma=G_0^{-1}-[\mathcal{G}^u_\sigma]^{-1}$, describes interaction-induced corrections to the non-interacting Green's function $G_0$.
The poles of $-\text{Im}[\Sigma](k,\omega)$ are where the zeros of the Green's function are located and are responsible for in-gap zerons~\cite{Mitra2026, Setty2026}.
The broadening term $+i\eta$ is added to the denominator of Eq.~\ref{eqn:greens} to broaden and smooth the spectral peaks.
By varying $V$, we calculate $\mathcal{A}_\sigma(k,\omega)$ and keep track of the poles and the zeros of the Green's-function across the Brillouin Zone (BZ), i.e., $k=0,1\dots L\cdot2\pi/L$.

Our training dataset consists of the model with $L=8, U=15$ and the $V$ is varied from -20 to 0. The half-filling$\pm$1 Hamiltonians and the lowest eigenvector and eigenvalue for half-filling Hamiltonian is provided as the input dataset. The output dataset is $A(k,\omega)$, the spectral function across the BZ and energy.
1,100 values -- 1,000 for training and 100 for testing -- are randomly sampled without replacement from the range $[0,1.333]$ and used as $-V/U$ with $U=15$, to generate the datasets. The random numbers are sampled using Latin Hypercube Sampling to obtain a uniform distribution.

\section{Neural-Network Model}

The neural-network model is designed to learn a direct mapping from the exact-diagonalization (ED) input data to the corresponding spectral output. For the 8-site Hubbard model at half-filling $\pm 1$, the ED calculation involves Hamiltonian matrices of size $3920\times3920$. In the conventional workflow, the ground-state eigenvalue and eigenvector with 4900 elements at half-filling are first obtained, and the Hamiltonians in the half-filling $\pm 1$ particle sectors are then diagonalized. Using the lowest few hundred eigenvalues and eigenvectors, typically around $100$--$500$ depending on the chosen energy range $\omega$, the spectral function $A(k,\omega)$ is calculated. This spectral function depends on both momentum $k$ and energy $\omega$. For $L=8$, we choose $L+1=9$ momentum values, $k=0,1,\ldots,L$, and the full spectral function is represented on $41$ energy points.

\begin{figure}[t]
    \centering
    \includegraphics[width=1\linewidth]{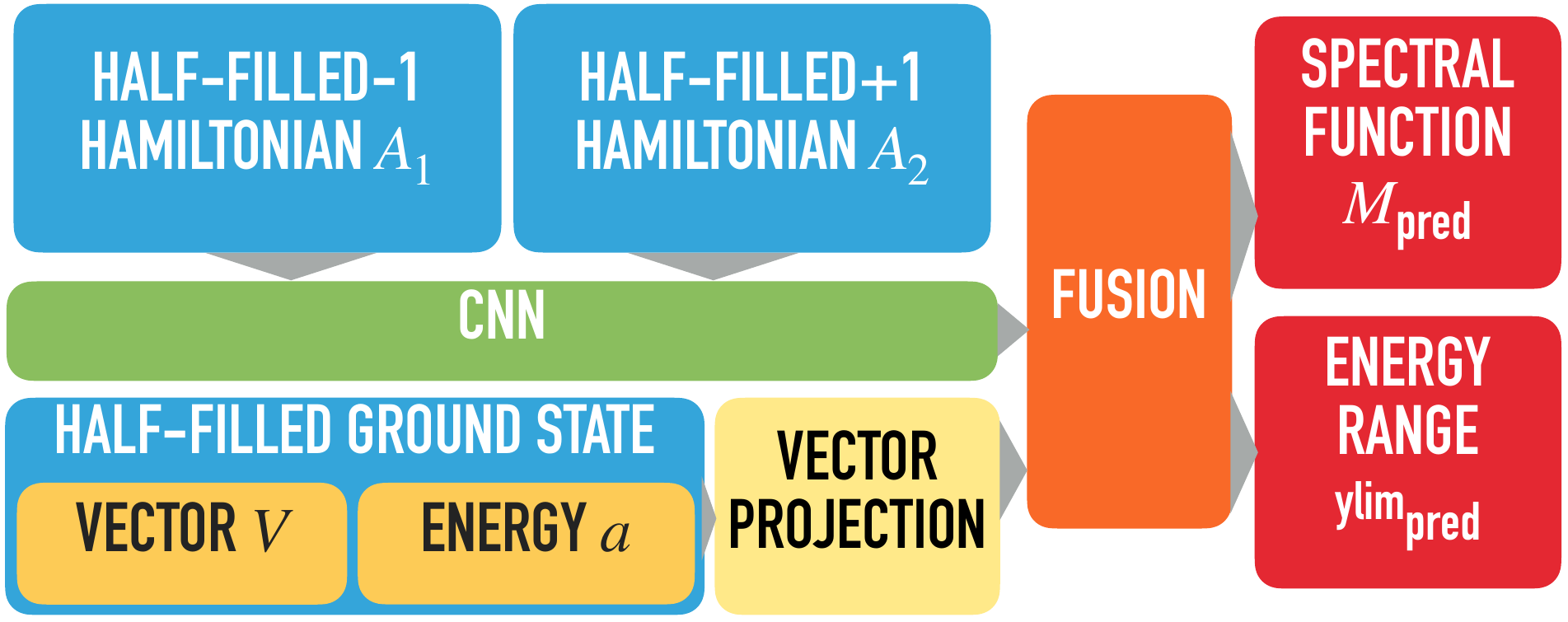}
    \caption{Pipeline of obtaining spectral function from Hamiltonian. The Hamiltonians in the half-filling$\pm$1 particle sectors are processed through a CNN, while the half-filled ground-state vector and energy are passed through a separate vector-projection branch. The resulting features are fused and used to predict the spectral function and energy range.}
    \label{fig:pipeline}
\end{figure}

In the machine-learning formulation, this ED-based procedure is recast as a supervised transformation problem as shown in Fig.~\ref{fig:pipeline}. Each training sample consists of two large sparse matrices, $A_1$ and $A_2$ for half-filling-1 and half-filling+1 Hamiltonians respectively, a scalar parameter ground state energy $a$ and  vector $V$, together with the target spectral matrix $A_\sigma(k,\omega)$, denoted as $M$ and the energy-window limits $\mathrm{ylim}$. The matrices $A_1$ and $A_2$ have size $3920\times3920$ and are loaded from \texttt{.npz} files, converted to dense \texttt{float32} arrays, and stacked along the channel dimension to form the CNN input tensor
$$
A \in \mathbb{R}^{2\times3920\times3920}.
$$

The scalar $a$ is represented as a one-dimensional tensor, while the vector $V$, which contains the ground-state eigenvector information used as an additional conditioning input, is loaded as a memory-mapped array and reshaped into a vector of length $V_{\mathrm{dim}}$. In the present implementation, the default value is $V_{\mathrm{dim}}=4900$, which is slightly larger than the dimension of the Hamiltonian matrices. Therefore, the full input to the network is the tuple $(A,a,V)$, where $A$ contains the high-dimensional matrix information and $(a,V)$ provide additional conditioning information for the prediction.

The output of the neural network has two parts. The first output is the predicted spectral matrix $M_{\mathrm{pred}}$. The target matrix $M$ has $41$ rows and $9$ columns, corresponding to $41$ energy values and $9$ momentum points. The model predicts $M_{\mathrm{pred}}$ with shape $(m_{\mathrm{rows}},m_{\mathrm{cols}})$, where $m_{\mathrm{rows}}=41$ and $m_{\mathrm{cols}}=9$. Since the system is a one-dimensional lattice with $L=8$, the number of momentum columns satisfies $m_{\mathrm{cols}}=L+1$. The second output is a two-component vector, $\mathrm{ylim}{\mathrm{pred}}$, which predicts the lower and upper limits of the relevant energy window, for example a range such as $[-10,12]$. For a batch of size $B$, the model therefore returns
$$
M_{\mathrm{pred}}\in\mathbb{R}^{B\times41\times9},
\qquad
\mathrm{ylim}_{\mathrm{pred}}\in\mathbb{R}^{B\times2}.
$$

Because the system is one-dimensional, the spectral function satisfies the symmetry relation
$$
A(k,\omega)=A(L-k,\omega).
$$
This physical constraint is imposed directly on the predicted spectral matrix by averaging the corresponding momentum columns after the matrix head is evaluated.

\begin{figure}[t]
    \centering
    \includegraphics[width=1\linewidth]{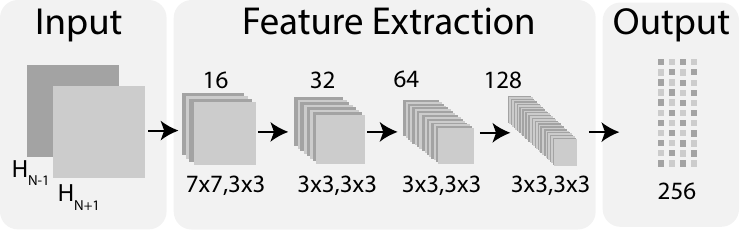}
    \caption{CNN model architecture: The inputs are particle-addition and particle-removal Hamiltonian matrices and the output is 256 channels of extracted features. The feature extraction is performed using five resolution resolving stages using ten convolutional blocks.}
    \label{fig:cnn}
\end{figure}

The architecture, implemented as \texttt{HubbardSpectralCNN}, consists of a convolutional encoder for the two-channel matrix input, separate fully connected encoders for the conditioning variables, and a fused latent representation followed by two prediction heads. The CNN encoder, shown in Fig.~\ref{fig:cnn} contains ten convolutional blocks arranged as five resolution-reduction stages. The first block uses a $7\times7$ convolution with stride 2 and padding 3, reducing the input from $3920\times3920$ to $2000\times2000$, followed by a $3\times3$, stride-1 convolution at the same resolution. The next four stages each contain a $3\times3$, stride-2 convolution followed by a $3\times3$, stride-1 convolution, progressively reducing the spatial size as $2000\to1000\to500\to250\to125$. At the same time, the channel dimension increases from the base channel number C to 2C, 4C, 8C, and finally 16C. Each convolutional block is followed by GroupNorm and a SiLU activation, with GroupNorm chosen for stability at small batch sizes. The final CNN feature map is passed through a lightweight spatial attention-pooling layer, which learns a weight for each spatial position and returns a weighted feature vector. This pooled CNN representation is concatenated with the encoded scalar $a$ and vector $V$, passed through fully connected fusion layers, and then mapped to the predicted spectral matrix $M_{\mathrm{pred}}$ and energy-window vector $\mathrm{ylim}_{\mathrm{pred}}$.

The conditioning variables are processed separately before being combined with the CNN features. The vector V is passed through a fully connected projection network with two linear layers and SiLU activations, producing a hidden representation of dimension 1024. The scalar input a is similarly projected through a smaller fully connected network into a 64-dimensional representation. These two conditioning embeddings are concatenated with the CNN feature vector obtained from attention pooling. The concatenated vector is then passed through a fusion network consisting of linear layers, SiLU activations, and dropout. The final latent vector is used by two output heads: one linear head predicts the flattened spectral matrix (M), which is reshaped into $m\times{\mathrm{rows}},m_{\mathrm{cols}}$, while the second linear head predicts the two energy-window values. The weights of both output heads are initialized with a small normal distribution and zero bias to stabilize the initial prediction scale.

The model is trained using supervised learning. The dataset is divided into training and validation subsets using a random split, with the validation fraction controlled by the parameter `val\_frac', whose default value is (0.2). During each epoch -- one complete pass through all batches in the training subset -- the model performs inference on the input tuple $(A,a,V)$, producing ($M_{\mathrm{pred}}$) and `ylim\_pred'. The loss function is a weighted sum of two mean-squared-error (MSE) terms: one for the spectral matrix and one for the energy-window prediction,
\begin{equation}
    \mathcal{L} = 
    w_M \times\mathrm{MSE}(M)
    +
    w_{\mathrm{ylim}} \times\mathrm{MSE}(\mathrm{ylim})
\end{equation}
The weights are chosen to be $w_M=1.0$ and $w_Y=0.1$ to give importance to the band structure estimation. The model is optimized using the AdamW optimizer with a default learning rate of $2\times 10^{-4}$ and weight decay $10^{-4}$. The training protocol supports automatic mixed precision, gradient accumulation, pinned-memory data loading, and GPU execution when CUDA is available. After each epoch, validation losses are computed without gradient updates, the training and validation metrics are written to a JSON-lines log file, and both the most recent checkpoint and the best-validation checkpoint are saved. This protocol allows the trained network to be used later for inference, where the expensive diagonalization and Green’s function post-processing steps are replaced by a single forward pass through the CNN-based surrogate model.

\begin{figure}[t]
    \centering
    \includegraphics[width=1\linewidth]{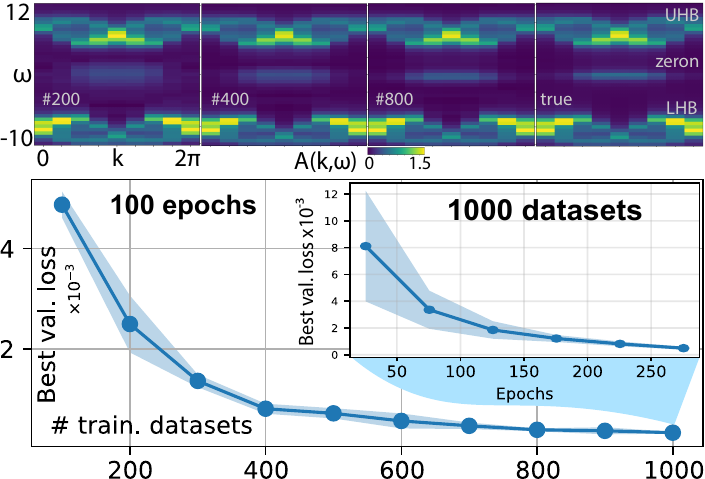}
    \caption{ The top row shows how the resolution and accuracy of the predicted spectral function for a test dataset improve as the number of training datasets increases, for $V/U=-0.65505$. The last plot shows the true spectral function from ED, with LHB, UHB and zeron highlighted. The bottom panel presents the best validation loss versus training-set size after 100 epochs, while the inset gives the best validation loss versus epochs for 1,000 training datasets.}
    \label{fig:learn}
\end{figure}

\section{Results and Studies}

The CNN model is trained on 1,000 datasets for $300$ epochs using an $80{:}20$ training--validation split. To evaluate the dependence of the model performance on the amount of available training data, we train the network using different dataset sizes while keeping the optimized architecture and hyperparameters fixed. The loss function is then used as the main quantitative measure of prediction accuracy.

Fig.~\ref{fig:learn} summarizes the learning behavior of the optimized CNN model. The top row provides a visual comparison of the predicted spectral function as the training-set size is increased, and also true spectral function with UHB, LHB and zeron highlighted. The improvement is especially visible in the spectral-weight distribution between the LHB and UHB. For smaller training sets, the CNN captures the broad overall structure of the spectrum but gives a less resolved description of the midgap zeron feature. As the number of training datasets is increased, the predicted mid-gap zeron spectral function becomes sharper and more closely follows the target ED result. This shows that the model learns the main Hubbard-band structure relatively quickly, while the finer midband zeron feature requires a larger training set and longer optimization.

The bottom panel shows the best validation loss as a function of the number of training datasets. The systematic decrease in validation loss with increasing dataset size indicates that the CNN benefits from additional training examples and is able to extract more accurate features from the ED Hamiltonian inputs. The inset further shows the evolution of the validation loss with training epochs for the full dataset. The continued improvement with epoch number demonstrates that the model does not immediately saturate at early training times and that longer training allows the network to refine the mapping between the Hamiltonian, auxiliary input vector, and the corresponding spectral function.

A representative comparison between the exact ED spectral function and the CNN prediction is shown in Fig.~\ref{fig:learn} top panel. Overall, the CNN reproduces the main spectral features, including the positions of the dominant spectral bands at UHB, LHB and the midband zeron and the qualitative distribution of spectral weight. The most noticeable discrepancy occurs near the midband zeron region, where the ED result contains a slightly sharper feature due to the zeron than the CNN prediction. This difference suggests that the network tends to smooth narrow spectral structures, particularly when they carry less spectral weight than the dominant Hubbard bands. Nevertheless, the comparison demonstrates that the CNN successfully learns the global structure of the spectral function and gives a physically reasonable approximation of the ED output.

The observed behavior is consistent with the learning curves in Fig.~\ref{fig:learn} bottom panel. Increasing the dataset size and the number of training epochs improves the prediction of the midband feature, making it sharper and closer to the exact result. Therefore, the remaining difference between the predicted and exact spectra is not a failure to identify the relevant spectral region, but rather a limitation in resolving fine spectral details with the present training size and model capacity. These results show that the CNN provides a reliable surrogate for the ED spectral calculation while preserving the main spectral features of the Hubbard model. To obtain a CNN model which reduces the error and computational time, without sacrificing the result quality, the model architecture, and two hyperparameters are optimized in the following subsections. In addition, an ablation test is performed by randomizing the fully connected vector-projection block to determine how strongly the predictions depend on this branch relative to the Hamiltonian-processing CNN branch.

\begin{figure}[b]
    \centering
    \includegraphics[width=\linewidth]{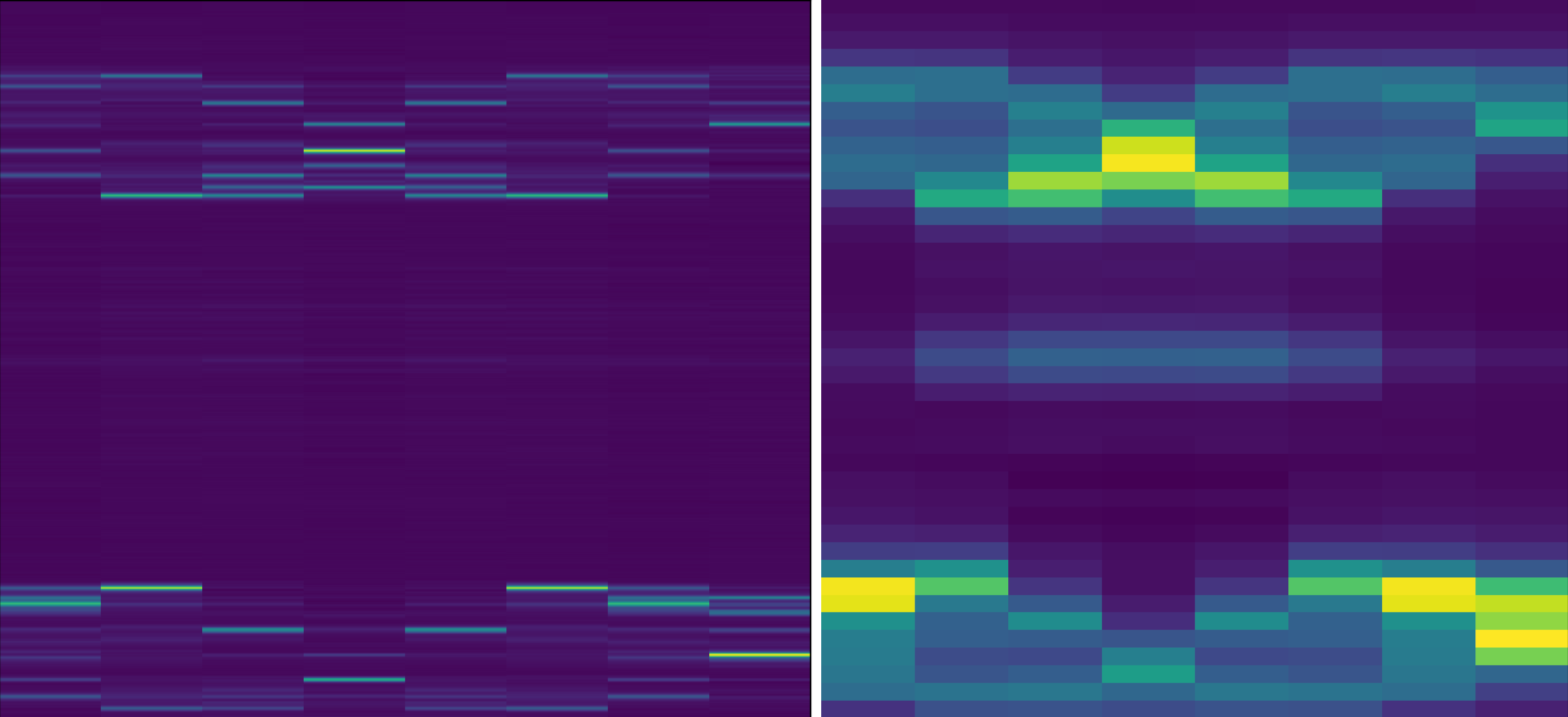}
    \caption{Representative side-by-side comparison of the toy study (left) and the current model (right). The impurity value is $V/U=0.66$. The old calculation used a sharper spectrum with $\eta=0.05$ and 4,001 energy points, whereas the current calculation uses $\eta=0.5$ and 41 energy points. In addition to the substantial decrease in MSE, the current prediction clearly recovers the midgap zeron, which was barely visible in the toy-study prediction.}
    \label{fig:toy_comparison}
\end{figure}

\subsection{Toy study}
As an initial toy study, we used pseudo-random sampling without replacement to select 100 spectra, which were divided into 85 training and 15 validation samples, together with 10 independent test samples. This preliminary calculation used the sharper broadening $\eta=0.05$ and represented each spectrum on 4,001 energy points. The original one-dimensional CNN did not process the full Hamiltonian matrices directly; instead, it was trained on five derived one-dimensional channels constructed from matrix--vector products, matrix diagonals, and the ground-state vector, conditioned on the ground-state energy and summary statistics of that vector. The current study uses Latin hypercube sampling to obtain a more uniform coverage of the impurity range, increases the dataset to 1,000 samples plus 100 test samples, uses the smoother broadening $\eta=0.5$ on 41 energy points, and replaces the toy architecture with the two-dimensional CNN described above. The present model operates directly on the particle-addition and particle-removal Hamiltonian matrices, uses separate encoders for the ground-state energy and vector, applies spatial-attention pooling, and enforces the momentum symmetry of the output. Together, these changes reduce the best validation MSE from $1.034\times10^{-1}$ in the toy study to $3.260\times10^{-4}$. More importantly, as shown in Fig.~\ref{fig:toy_comparison}, the improvement is qualitative: the low-weight midgap zeron was nearly invisible in the earlier prediction, whereas it is clearly resolved by the current model alongside the LHB and UHB.

\begin{figure}[b]
    \centering
    \includegraphics[width=1\linewidth]{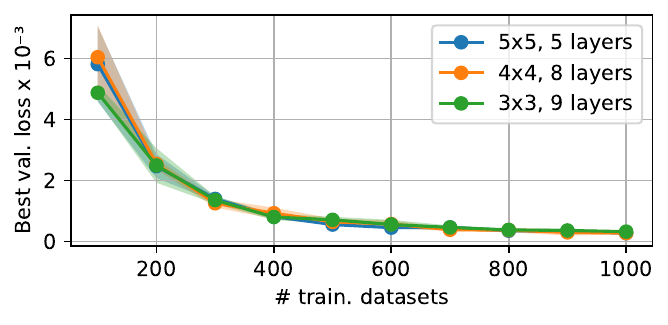}
    \caption{Plot of training loss vs number of samples for different kernel sizes. No significant difference is observed.}
    \label{fig:learn_kernel}
\end{figure}

\subsection{Kernel Sizes and Layers}

To examine the sensitivity of the CNN performance to the convolutional kernel size, we compared three architectures with different kernel sizes and depths. The baseline model uses nine convolutional layers with $3\times 3$ kernels, reducing the Hamiltonian matrix from $2000\times 2000$ to $125\times 125$ while increasing the number of channels from 16 to 256. For comparison, we also tested architectures with $4\times 4$ and $5\times 5$ kernels, using 8 and 5 convolutional layers, respectively, so that the total number of trainable parameters remains approximately comparable across models. As shown in Fig.~\ref{fig:learn_kernel}, the learning curves for the three architectures are nearly identical over the full range of training-set sizes. This indicates that, within the range considered here, the model performance is not strongly dependent on the kernel size or the corresponding convolutional depth. Therefore, the smaller $3\times 3$ kernel architecture is sufficient and is used as the default model.

\subsection{Broadening parameter}

\begin{figure}[b]
    \centering
    \includegraphics[width=1\linewidth]{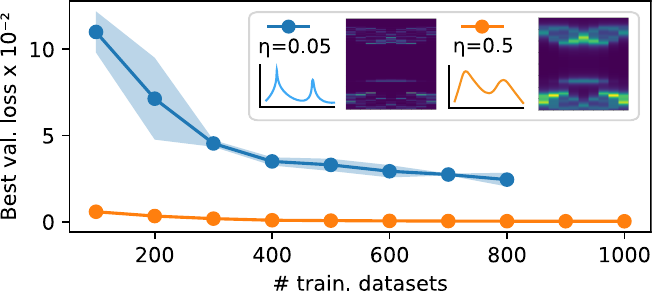}
    \caption{Plot of training loss vs number of samples for different values of broadening parameter $\eta$. Significant improvement is observed for larger value of $\eta$. In the inset, the spectral functions are plotted for both cases.}
    \label{fig:learn_eta}
\end{figure}

The broadening parameter $i\eta$ in the Green's function denominator controls the effective width of the spectral peaks. In the limit of very small $\eta$, the spectral function approaches a collection of sharp delta-like peaks, making the target output highly localized and difficult for the CNN to learn from a finite training set. Conversely, a larger $\eta$ produces smoother spectra by distributing the spectral weight over a broader energy range, thereby increasing the number of nonzero target values available during training. To quantify this effect, we trained the model using different values of $\eta$, as shown in Fig.~\ref{fig:learn_eta}. For $\eta=0.05$, the validation loss remains approximately an order of magnitude larger than for $\eta=0.5$, indicating that sharper spectral features significantly reduce the learning efficiency. We therefore use $\eta=0.5$ in this work, as it provides a smoother and more learnable representation of the spectral function while still preserving the main spectral features relevant to the prediction task.

\subsection{Energy count}

\begin{figure}[t]
    \centering
    \includegraphics[width=1\linewidth]{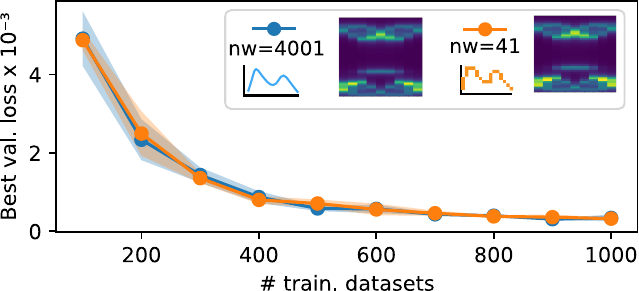}
    \caption{Learning curve for 4001 energy values and 41 energy values. The model size is much smaller for smaller number of energy values -- it decreases from 26.7M to 8.4M. In the legend inset, the spectral functions are plotted for both cases.}
    \label{fig:learn_nw}
\end{figure}

The number of energy values used to represent the spectral function controls the resolution of the output spectrum and, consequently, the size of the ML model. A finer energy grid produces a higher-resolution spectral image allowing sharper features to be observed, but it also increases the number of trainable parameters, making the model more prone to overtraining. We therefore compare two choices, $n_{\omega}=41$ and $n_{\omega}=4001$, as shown in Fig.~\ref{fig:learn_nw}. The learning curves show no significant improvement in validation loss when using the much finer grid, but the model faithfully reproduces the UHB, LHB and zeron. Additionally, increasing the number of energy values from 41 to 4001 increases the model size from 8.4M to 26.7M parameters.
Therefore, we use $n_{\omega}=41$ throughout this work, since it provides comparable performance with a substantially smaller model. 

\subsection{Randomization of the fully connected vector projection}

An important question is whether the model actually uses the spatial structure of the Hamiltonian matrices or whether its large fully connected branch acts primarily as a parameter-to-spectrum ``painter.'' In particular, the two linear layers in the vector-projection block (see Fig.~\ref{fig:pipeline}) where there is no convolutional non-linearities are absent, \texttt{v\_proj}, contain 6,068,224 of the model's 8,411,476 trainable parameters, or approximately $72.1\%$. Because this block processes the 
additional information from auxiliary ground-state vector of the half-filled Hamiltonian before fusion with the CNN features, its large parameter count raises the possibility that it could dominate the prediction and generate the spectral image with little sensitivity to the Hamiltonian branch, which contains the structural information.

\begin{figure}[b]
    \centering
    \includegraphics[width=1\linewidth]{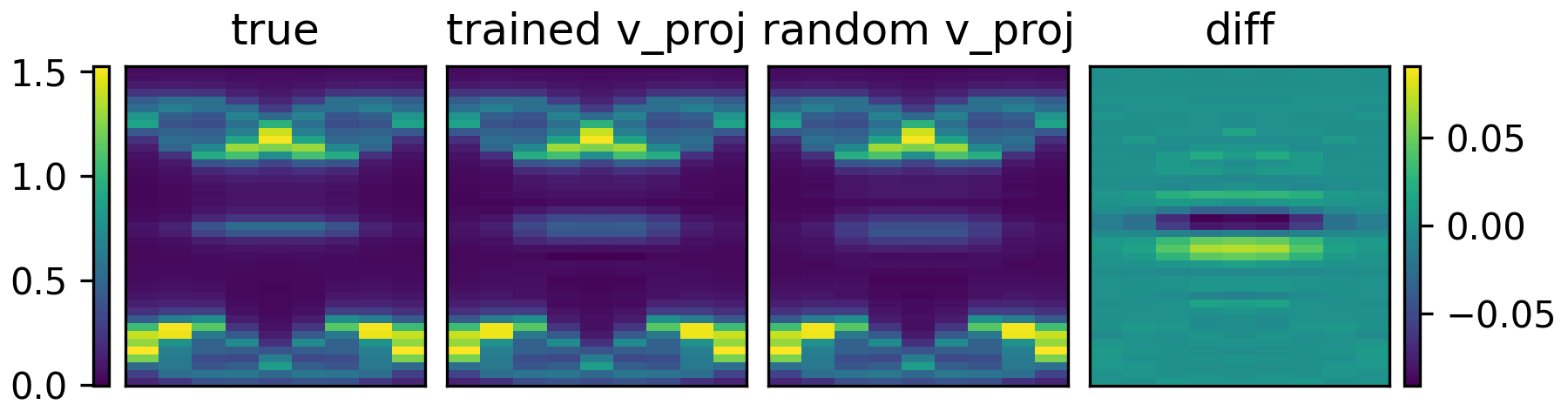}
    \caption{Comparison of the exact ED spectrum (true), the prediction from the fully trained model (trained \texttt{v\_proj}), and the prediction obtained after replacing the trained weights and biases of the \texttt{v\_proj} block with randomly initialized values (random \texttt{v\_proj}). The rightmost panel shows the difference between the trained and randomized predictions.}
    \label{fig:random_vproj}
\end{figure}

To test this possibility, we replaced all trained weights and biases in \texttt{v\_proj} by freshly initialized random values while leaving the convolutional encoder, fusion layers, and output heads unchanged, and compared the resulting spectra with the predictions of the original trained model.
 The procedure allows one to test an ML model without \texttt{v\_proj} block without going through the training process.
The randomized spectra retained the broad spectral structure, as shown in Fig.~\ref{fig:random_vproj}, and differed from the original predictions by a small MSE change of only $6.7\%$ but a substantial increase of median MSE relative to true ED target by a factor of $2.34$. Although the ablation indicates reduction of quantitative accuracy and partial redundancy and robustness to the vector-projection weights, the learned \texttt{v\_proj} block is not predominantly responsible determining the output spectrum; substantial spectral information remains encoded in the Hamiltonian-processing and downstream branches of the neural network.

\section{AI advantage}

\begin{figure}[t]
    \centering
    \includegraphics[width=1\linewidth]{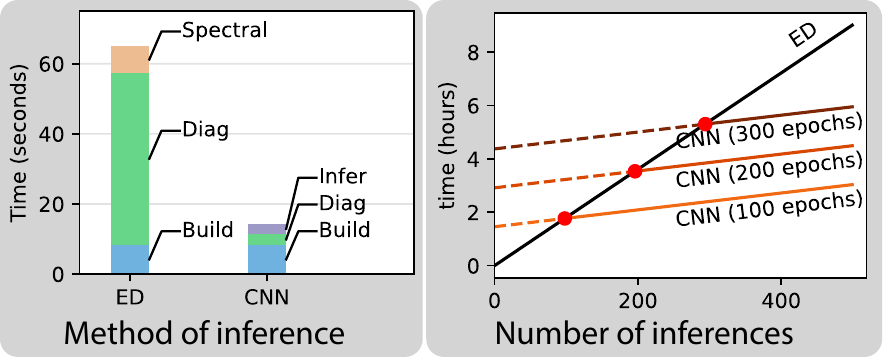}
    \caption{The bar plot showing the different steps of spectral function using ED vs CNN, where CNN outperforms based on time. ED requires building and diagonalizing three Hamiltonians before calculating the spectral function, whereas CNN requires only one diagonalization for the ground state, followed by ML inference. The line plot shows comparison between the cumulative time taken to perform ED calculations and the time taken to perform CNN calculations for different training durations. The intercept of each CNN curve corresponds to the training time, while its slope gives the inference time per spectrum. }
    \label{fig:advantage}
\end{figure}

The calculation of spectral functions using ED involves three main computational steps, constructing the relevant Hamiltonian matrices, obtaining the ground state and low-lying excited states, and evaluating the Green's function over the desired energy range.
as shown in Fig.~\ref{fig:advantage} left panel: building three Hamiltonian matrices, diagonalizing them to obtain the ground state and low-lying excited states, and calculating the spectral function over the desired energy range. For the 8-site Hubbard lattice considered here, our benchmarks show that the full ED workflow requires approximately one minute of CPU time for each parameter point, as shown in Fig.~\ref{fig:advantage}.

In the ML-assisted workflow, the Hamiltonian construction and ground-state calculation are still required, but the subsequent spectral-function calculation, including the computationally expensive determination of excited states and explicit Green's-function evaluation, is replaced by a forward pass through the trained CNN. For the same 8-site system, the CNN inference takes approximately 15 seconds of combined CPU--GPU time. Therefore, once the model has been trained, the cost of generating a new spectral function is substantially reduced. Since the CNN inference is not an iterative eigensolver and does not require repeated Green's-function evaluations over the full energy grid, its computational cost is expected to grow much more mildly than ED with increasing system size. This makes the ML approach increasingly advantageous for larger lattices, where full ED may become prohibitively expensive or impossible.

When the training time is included, the advantage of the ML approach appears after a certain break-even number of inferences. This behavior is illustrated in Fig.~\ref{fig:advantage} right panel, where the intercept of each CNN curve represents the training time, while the slope represents the inference time per parameter point. In contrast, the ED curve has essentially no training overhead, but a much larger cost per inference. The number of epochs therefore controls the tradeoff between predictive accuracy and computational efficiency: training for more epochs can reduce the validation loss, but it also increases the initial cost and shifts the break-even point to a larger number of inferences. Thus, for applications requiring spectra at many parameter values, the trained CNN provides a clear computational advantage over repeated ED calculations.

\subsection{Grad-CAM attribution analysis}
Once an ED calculation is performed, a useful question to ask is whether it is possible to determine which sectors of the Hamiltonian matrices, or which of the half-filling$+1$ and half-filling$-1$ Hamiltonians, contribute most to the spectral-function calculation. Such an inference would allow the physical states responsible for a band to be identified and checked with physical expectations. This can be performed using model-interpretability methods such as Grad-CAM~\cite{Selvaraju2017}, which produces a heatmap of the relevant sectors.

\begin{figure}[t]
    \centering
    \includegraphics[width=1\linewidth]{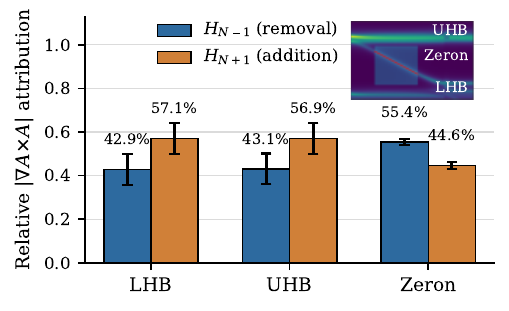}
    \caption{Mean relative gradient--input attribution $R_c$ [Eq.~\ref{eq:sector_attribution}] assigned to the $H_{N-1}$ (removal) and $H_{N+1}$ (addition) input matrices in the Grad-CAM study. Error bars denote standard deviations over the evaluated output pixels. The LHB and UHB have nearly identical sector weights, a negative result for the hypothesis that the learned representation cleanly separates particle-removal and particle-addition physics. Inset shows the UHB, LHB and zeron band at $k=\pi/2$ with the straight line fit for $V\in[-11,-4]$.}
    \label{fig:gradcam}
\end{figure}

To test whether the accurate spectra arise from a physically meaningful use of the two Hamiltonian inputs, we performed a target-specific Grad-CAM \cite{Selvaraju2017}. Because the Grad-CAM map is formed after the two Hamiltonian channels have been mixed by the encoder, we separately quantified their relative contributions using the direct gradient--input score

\begin{equation}
 \begin{aligned}
 S_c(k,\omega)&=\sum_{ij}\left|H_{c,ij}\frac{\partial A(k,\omega)}{\partial H_{c,ij}}\right|,\\
 R_c&=\frac{S_c}{S_{N-1}+S_{N+1}},
 \end{aligned}
 \label{eq:sector_attribution}
\end{equation}

where $c=N-1$ and $N+1$ denotes the particle-removal and particle-addition Hamiltonian, respectively. We averaged $R_c$ over all momenta and over $\omega\in[-12,-6.5]$ for the LHB and $\omega\in[2.85,8.35]$ for the UHB in 100 test samples, Fig.~\ref{fig:gradcam} inset showing the relevant $\omega$ ranges. For the dispersing zeron, the midband is fitted with a straight line at $k=\pi/2$ for a subset of test samples where it is linear and far from UHB or LHB, $V\in[-11,-4]$ to obtain an equation for the band vs impurity $\omega_0(V)$, highlighted in Fig.~\ref{fig:gradcam} inset. The scores are then evaluated a three-by-three momentum--frequency neighborhood centered on the tracked feature.

The result, shown in Fig.~\ref{fig:gradcam}, is negative with respect to the expected physical sector selectivity. The LHB has relative attributions $R_{N-1}=0.429\pm0.071$ and $R_{N+1}=0.571\pm0.071$, while the UHB gives the statistically indistinguishable values $R_{N-1}=0.431\pm0.070$ and $R_{N+1}=0.569\pm0.070$; the uncertainties are standard deviations across evaluated output pixels. Thus, although the LHB is generated by particle removal and the UHB by particle addition in the Lehmann representation, the trained network assigns nearly the same channel balance to both. The zeron, whose source is UHB for negative impurity, is also mixed, with $R_{N-1}=0.554\pm0.015$ and $R_{N+1}=0.446\pm0.015$. These observations do not establish a physically meaningful, sector-resolved decomposition of the prediction; rather, they reflect correlations between the inputs and their mixing within a single model that processes both Hamiltonian sectors, as is common in multichannel neural-network architectures. The present attribution analysis therefore fails an important physics-based validation test for correlated systems like Mott insulators, exposing a key vulnerability of neural networks: speed and predictive accuracy do not, by themselves, imply that the network has learned the underlying physics.

\section{Discussion and Conclusion}
The results establish a proof of principle for learning momentum-resolved interacting spectra directly from structured many-body Hamiltonians and ground-state data. Within the parameter range and spectral resolution considered, the CNN reproduces the global organization of $A(k,\omega)$, including the lower and upper Hubbard bands and the intervening Mott gap. Its predictive accuracy also extends to the much narrower, low-weight zeron and its evolution across the holon localization--delocalization boundary. This feature provides a particularly stringent test because its spectral weight is small relative to that of the Hubbard bands and its evolution involves correlated particle-addition and particle-removal processes. Capturing both spectral components shows that the surrogate can accommodate widely separated spectral scales rather than reproducing only the dominant background across two distinct phases.

The computational advantage arises from the reduced cost of each additional spectrum once the surrogate has been trained. ED remains necessary to generate the training targets and, for each input, to obtain the half-filled ground-state energy and wave function. The trained CNN nevertheless bypasses the repeated spectral calculations in the particle-addition and particle-removal sectors while maintaining predictive accuracy. Figure~\ref{fig:advantage} quantifies this tradeoff by including the costs of training-data generation and network optimization and determining the number of predictions required to reach computational break-even. Beyond this threshold, the benefit increases with the number of requested spectra, making the method well suited to dense parameter scans and repeated queries within the learned domain. For only a few parameter points, the initial ED and training costs may instead outweigh the savings. The present advantage therefore lies not in replacing ED entirely, but in converting repeated dynamical calculations into inexpensive inference.

The coexistence of broad Hubbard bands and a narrow zeron also exposes the limitations of mean-squared error as the sole measure of spectral accuracy. While mean-squared error provides a useful measure of the global reconstruction, it is dominated by the broad, high-weight Hubbard bands and can remain small even when the zeron is broadened, displaced, or underestimated. This limitation becomes more pronounced as the artificial broadening is reduced, because the sharper zeron occupies fewer frequency points and becomes increasingly sensitive to small energy shifts. A more complete assessment should therefore combine global error with feature-resolved quantities, including the zeron energy and spectral weight, the positions and integrated weights of the Hubbard bands, and spectral sum rules. Feature-weighted losses, adaptive frequency grids, and physical constraints offer promising routes to improving the recovery of such narrow spectral structures.

The present formulation differs from earlier spectral-learning approaches primarily in its representation of the input/output and representation learning. Previous studies have learned impurity spectra using kernel ridge regression trained on exact-diagonalization or numerical-renormalization-group data~\cite{Arsenault2014MLManyBodyAIM,Sturm2021ImpuritySpectraML}, neural networks trained on kernel-polynomial-method spectra~\cite{Walker2022}, generative models combined with tensor-network calculations~\cite{Koch2022}, and kernel methods for molecular spectra obtained from $GW$ or full-configuration-interaction calculations~\cite{Venturella2024ManyBodyGreenFunctionsML}. Here, the CNN receives consistently ordered Hamiltonian matrices in the one-particle-added and one-particle-removed sectors, together with the half-filled ground-state energy and wave function, and predicts the full momentum- and frequency-resolved single-particle spectral function. It thereby learns both an operator-to-spectrum mapping and intermediate representations extracted from the matrix inputs, rather than relying exclusively on scalar model parameters or physically motivated descriptors specified in advance, as in conventional descriptor-based linear or nonlinear regression. These learned representations may or may not be physically interpretable, and their physical content must be validated independently.  Weight sharing allows the CNN to process these high-dimensional inputs efficiently by extracting recurring matrix patterns within a fixed Fock-space ordering and combining them into a global spectral prediction. This operator-level representation into a CNN is a key distinction of the present approach and provides a controlled setting for testing how sector-resolved many-body physical information is reflected in the predicted spectrum.

These operator-level inputs also enable a stringent test of physical interpretability. The lower and upper Hubbard bands are associated with particle-removal and particle-addition processes, respectively, providing a known reference against which target-specific attribution can be assessed. Grad-CAM and gradient--input attribution do not recover this expected separation; instead, they assign nearly identical relative sector contributions to the two bands. This loss of sector selectivity can be understood from the channel-rotation layers, which mix the particle-addition and particle-removal inputs before subsequent feature extraction. Accurate and fast spectral prediction can therefore coexist with attribution maps that do not retain the expected physical decomposition. While this does not diminish the computational utility of the surrogate, it identifies a concrete requirement for interpretable models: sector information must be preserved by the architecture and validated through intervention-based tests, such as randomizing/masking selected input sectors to highlight physics learning.

Our Hamiltonian-to-spectrum mapping opens several routes for extending the present approach. Sparse and graph-neural-network (GNNs) input representations could exploit the connectivity already encoded in many-body Hamiltonians, and could provide access to larger systems and variable geometries while preserving the operator-level input. Incorporating particle/spin/orbital and lattice symmetries could further improve transfer across system sizes and Hamiltonian families, while physics-informed spectral constraints could enhance interpretability as well as the reconstruction of sharp, low-weight excitations. These developments build directly on the present results and could broaden Hamiltonian-informed spectral learning from dense parameter scans within a given model to wider classes of interacting quantum systems.

In conclusion, we have developed an ED-trained CNN that maps structured many-body Hamiltonians in the one-particle-added and one-particle-removed sectors, together with the half-filled ground-state energy and wave function, to the full momentum- and frequency-resolved spectrum $A(k,\omega)$. Across the range of impurity strengths, including the holon localization--delocalization boundary, the model reproduces the global Hubbard-band structure and the evolution of the narrow, low-weight zeron, establishing the feasibility of operator-informed learning across widely separated spectral scales and phases. Once trained, the surrogate avoids repeated spectral calculations in the addition and removal sectors and provides a quantifiable computational benefit beyond the break-even number of predictions. Grad-CAM attribution analysis provides a complementary insight: channel mixing can obscure the expected sector-resolved physical interpretation even when the predicted spectra remain fast and accurate, demonstrating that physical interpretability must be validated independently. Together, these results establish a practical proof of principle for fast Hamiltonian-informed spectral surrogates and provide clear design principles for more scalable and physically transparent models of dynamical observables.

\section{Acknowledgments}
S.M and C.S are supported by Iowa State University start-up funds and Laboratory Directed Research and Development program at Ames Lab
with the U.S. Department of Energy.
The research reported in this paper is partially supported by the HPC@ISU equipment at Iowa State University, some of which has been purchased through funding provided by NSF under MRI grants number 1726447 and MRI2018594. \\
\newline
$\dagger$ email for correspondence: csetty@iastate.edu
\bibliography{References}

\end{document}